\documentclass[aps, prb, twocolumn, superscriptaddress, letterpaper]{revtex4-2}

\usepackage{graphicx} 
\usepackage{amssymb}
\usepackage{amsmath}
\usepackage{float}
\usepackage{txfonts}
\usepackage{bm}
\usepackage{color}
\usepackage[colorlinks=true, linkcolor=blue, anchorcolor=black, citecolor=blue, filecolor=black, menucolor=black, runcolor=black, urlcolor=blue]{hyperref}
\usepackage{mathrsfs}

\usepackage[normalem]{ulem} 

\begin{document}

\title{Multipole Topological Dissipation via Coherent Interference}

\author{Mousam Dey}
\thanks{These authors contributed equally.}
\affiliation{Department of Physics, Indian Institute of Technology Bombay, Mumbai 400076, India}

\author{Xinrong Xie}
\thanks{These authors contributed equally.}
\affiliation{State Key Laboratory of Extreme Photonics and Instrumentation, College of Information Science and Electronic Engineering, Zhejiang University, Hangzhou 310027, China}
\affiliation{International Research Center for Information Science and Electronic Engineering, Zhejiang University, Haining 314400, China}

\author{Dheerendra Singh}
\affiliation{Department of Physics, Indian Institute of Technology Bombay, Mumbai 400076, India}

\author{Manjima Sudheer}
\affiliation{Division of Physics and Applied Physics, School of Physical and Mathematical Sciences, Nanyang Technological University, Singapore 637371, Singapore}

\author{Rimi Banerjee}
\affiliation{Department of Physics, Indian Institute of Technology, Kharagpur 721302, India}

\author{Zhaozhen Dong}
\affiliation{State Key Laboratory of Extreme Photonics and Instrumentation, College of Information Science and Electronic Engineering, Zhejiang University, Hangzhou 310027, China}
\affiliation{International Research Center for Information Science and Electronic Engineering, Zhejiang University, Haining 314400, China}

\author{Yulin Du}
\affiliation{State Key Laboratory of Extreme Photonics and Instrumentation, College of Information Science and Electronic Engineering, Zhejiang University, Hangzhou 310027, China}
\affiliation{International Research Center for Information Science and Electronic Engineering, Zhejiang University, Haining 314400, China}

\author{Gui-Geng Liu}
\affiliation{Department of Electronic and Information Engineering, School of Engineering, Westlake University, Hangzhou 310030, China}

\author{Fei Gao}
\email{gaofeizju@zju.edu.cn}
\affiliation{State Key Laboratory of Extreme Photonics and Instrumentation, College of Information Science and Electronic Engineering, Zhejiang University, Hangzhou 310027, China}
\affiliation{International Research Center for Information Science and Electronic Engineering, Zhejiang University, Haining 314400, China}

\author{Baile Zhang}
\email{blzhang@ntu.edu.sg}
\affiliation{Division of Physics and Applied Physics, School of Physical and Mathematical Sciences, Nanyang Technological University, Singapore 637371, Singapore}
\affiliation{Centre for Disruptive Photonic Technologies, Nanyang Technological University, Singapore 637371, Singapore}

\author{Subhaskar Mandal}
\email{subhaskar@iitb.ac.in}
\affiliation{Department of Physics, Indian Institute of Technology Bombay, Mumbai 400076, India}


\begin{abstract}
Engineering dissipative coupling offers a powerful means of controlling the dynamics of open systems, with applications ranging from nonreciprocal transport and amplification to the stabilization of quantum entanglement. However, engineering prescribed dissipative interactions remains challenging, as existing realizations largely rely on platform-specific mechanisms, while conventional auxiliary-mediated coupling schemes introduce unwanted onsite self-energy alongside the desired dissipative coupling. Here, we introduce a general four-site scheme that exploits coherent interference between two auxiliary-mediated pathways. Destructive interference cancels the induced onsite self-energy at the operating energy, while constructive interference generates purely dissipative coupling with controllable magnitude and sign. As concrete demonstrations of this approach, we realize dipole and quadrupole topological dissipation in one- and two-dimensional lattices, respectively, with topological edge and corner modes protected by gaps in the imaginary-energy spectrum. We experimentally demonstrate these phenomena using spatially coupled electrical resonators fabricated on printed circuit boards, with the topological modes characterized through circuit admittance measurements. Our results establish a general framework for engineering prescribed dissipative interactions in coherent wave systems, opening new possibilities for exploring nonlinear topological dissipation and developing unconventional photonic devices.
\end{abstract}

\maketitle

Dissipation is traditionally regarded as an unwanted effect that causes energy loss and limits the performance of physical systems. However, advances in non-Hermitian physics and reservoir engineering have established dissipation as a valuable resource for controlling the dynamics of open systems \cite{Ashida02072020,RevModPhys.93.015005}, with important implications for quantum computation and quantum-state engineering \cite{Verstraete2009,Harrington2022}. Beyond local gain and loss, engineering dissipative interactions between different sites has attracted significant interest in recent years, owing to their potential for quantum-limited amplification \cite{PhysRevLett.112.133904}, nonreciprocal photon transport and amplification \cite{PhysRevX.5.021025,Fang2017,Vega2025}, stabilization of local and remote quantum entanglement \cite{Brown2022,PRXQuantum.5.030346}, and preparation and stabilization of correlated many-body quantum states \cite{Mi2024}. Unlike conventional coherent coupling, which produces energy splitting along the real axis, purely dissipative coupling generates imaginary-energy splitting, allowing collective modes to be distinguished by their decay rates. Engineering such interactions at the lattice level therefore offers opportunities to control collective decay dynamics and realize unconventional phases of matter, including topological phases governed by dissipative rather than coherent interactions \cite{Bardyn_2013,Leefmans2022}. Fully exploiting these possibilities, however, requires a general approach to engineering dissipative interactions with independently prescribed coupling strengths and signs in spatially coupled wave systems.

While dissipative coupling has been realized in diverse physical platforms, existing approaches largely rely on platform-specific mechanisms. For instance, topological dissipation has been experimentally demonstrated in time-multiplexed photonic resonator networks, where lattice geometries are encoded in synthetic rather than spatial dimensions using engineered optical delay lines \cite{Leefmans2022,Parto2023}, and in atomic spin-wave lattices where dissipative interactions arise naturally from atomic diffusion \cite{PhysRevLett.130.153602}. Related phenomena have also been demonstrated in thermal networks, where energy transport is inherently dissipative \cite{adma.202202257,adma.202210825,Xu2023,Liu2024,10.1063/5.0292394}. However, conventional thermal diffusion lacks the phase-sensitive interference inherent to coherent wave systems. Of particular interest is the ability to engineer prescribed dissipative interactions between spatially distinct optical resonators, where coherent coupling arises naturally and the interplay of wave interference, dissipation, and optical nonlinearities offers opportunities to explore unconventional physics and develop functional photonic devices \cite{Roy2023,Dutt2024}.

A promising approach is to generate effective dissipative coupling by connecting two primary sites through a lossy auxiliary site. Such reservoir-mediated schemes have enabled the realization of dissipatively coupled optical waveguide arrays, including recent demonstrations of one-dimensional topological dissipation \cite{Mukherjee2017,bk7q-6r9d}. However, a fundamental challenge arises when the auxiliary degree of freedom is eliminated, as the desired intersite coupling is generally accompanied by additional onsite self-energy contributions of comparable magnitude \cite{10.1021acsphotonics.0c01053,PhysRevLett.129.273601}. While these contributions can be compensated in an isolated dimer or absorbed into a uniform background in suitable periodic lattices, finite geometries introduce nonuniform onsite terms that depend on local coordination, necessitating site-dependent compensation to recover the intended Hamiltonian \cite{bk7q-6r9d}. This becomes particularly challenging when constructing higher-dimensional lattices with different coupling strengths, signs, and boundary terminations. A coupling mechanism that intrinsically separates the engineering of dissipative hopping from the induced onsite self-energy would therefore provide a versatile building block for designing complex dissipative lattice Hamiltonians. A particularly compelling example is the celebrated framework of multipole topology \cite{doi:10.1126/science.aah6442}, whose realization requires precise control over intersite couplings and the preservation of relevant lattice symmetries.

Here, we introduce a general four-site interference scheme for engineering effective dissipative intersite coupling while cancelling the induced onsite self-energy at the operating energy. By combining two auxiliary pathways with opposite effective gain and loss, the unwanted diagonal contributions cancel, whereas the off-diagonal contributions add to produce a controllable purely imaginary coupling. The resulting system reproduces the target eigenenergies of an ideal dissipative dimer, with eigenstates approaching the ideal dimer modes in the appropriate parameter regime. Importantly, reversing the auxiliary gain/loss configuration switches the sign of the effective dissipative coupling. As concrete demonstrations of this approach, we construct one-dimensional Su--Schrieffer--Heeger (SSH) and two-dimensional quadrupole lattices whose topological bandgaps and boundary modes occur in the imaginary-energy spectrum. The ability to control the signs of the dissipative hoppings enables the required $\pi$-flux configuration for quadrupole topology \cite{doi:10.1126/science.aah6442}. We experimentally demonstrate these phenomena using spatially coupled LCR resonators fabricated on printed circuit boards (PCBs), observing topological edge and corner modes through circuit admittance measurements. Our results establish a general approach to engineering multipole topological dissipation in spatially coupled wave systems, providing a route to constructing higher-dimensional lattices with prescribed dissipative interactions while suppressing unwanted onsite self-energy. Beyond electrical circuits, the proposed scheme could be extended to coupled optical resonators, opening possibilities for exploring the interplay of dissipative band topology, wave interference, nonlinear dynamics, and non-Hermitian phenomena, including unconventional lasing and mode-selection mechanisms \cite{PhysRevLett.129.013903}.

\begin{figure*}[t]
\centering
\includegraphics[width =  \textwidth]{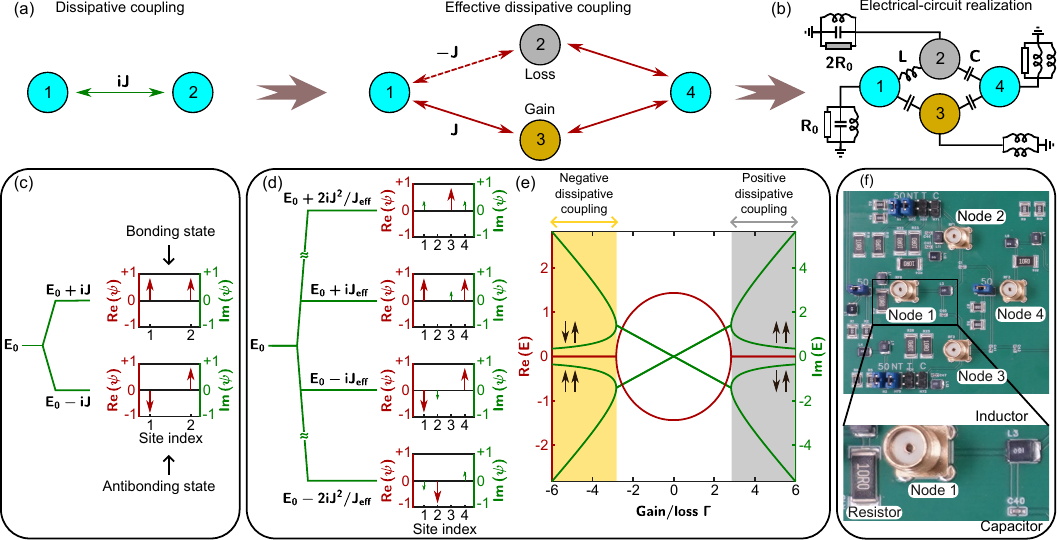}%
\caption{\textbf{Universal scheme for self-energy-free dissipative coupling. a} Schematic illustration of dissipative coupling between two sites and its realization using a four-site model. The main sites (1 and 4) are coupled through two auxiliary sites (2 and 3), which exhibit loss and gain, respectively.  \textbf{b} The corresponding electrical circuit implementation. \textbf{c} Eigenenergies and corresponding bonding and antibonding eigenstates of two dissipatively coupled sites. \textbf{d} Eigenenergies and eigenstates of the four-site model, demonstrating their close agreement with those of the ideal dissipatively coupled two-site system in \textbf{c}. The auxiliary-site contributions to the two relevant eigenstates are strongly suppressed, while the remaining two modes are well separated along the imaginary-energy axis. \textbf{e} Phase diagram illustrating the parameter regime in which effective dissipative coupling is achieved. Reversing the sign of the gain/loss parameter $\Gamma$ interchanges the bonding and antibonding eigenstates, corresponding to a reversal in sign of the effective dissipative coupling. \textbf{f} Photograph of the fabricated PCB implementing the four-site model. Throughout this work, we set $E_0=0$ and $J=1$.}
\label{Fig1}
\end{figure*}

\par\vspace{0.8em}
\noindent{\large\textbf{Results}}\\
\noindent\textbf{Theoretical model} 
\par\noindent
Two sites coupled through an ideal dissipative coupling $iJ$ support bonding (in-phase) and antibonding (out-of-phase) states, separated by a purely imaginary energy splitting $2iJ$, without any splitting along the real-energy axis [Fig.~\ref{Fig1}(a,c)]. To realize such coupling, we seek to reproduce both the eigenenergies and eigenstates of this ideal system. We consider the four-site configuration shown in Fig.~\ref{Fig1}(a), where main sites 1 and 4 are indirectly coupled through auxiliary sites 2 and 3, carrying loss and gain, respectively. This configuration resembles a diamond plaquette with an effective $\pi$ flux, where the two coupling paths interfere destructively. Such interference is known to produce flat bands and compact localized states in diamond lattices \cite{Mukherjee:15,PhysRevLett.121.075502,Kremer2020}. Here, we combine this interference with balanced gain/loss to realize an effective purely imaginary coupling between the main sites, without introducing additional onsite self-energy. The Hamiltonian reads
\begin{align}\label{Eq1}
\mathcal{H}=
\begin{bmatrix}
E_0&-J&J&0\\
-J&E_0-i\Gamma&0&J\\
J&0&E_0+i\Gamma&J\\
0&J&J&E_0
\end{bmatrix},
\end{align}
where $\pm J$ denotes the coherent coupling strength between the main and auxiliary sites, $\Gamma$ denotes the gain/loss strength. For convenience, we write $i\Gamma=E_A+2iJ_{\mathrm{eff}}$, where $iJ_{\mathrm{eff}}$ is the desired dissipative coupling and $E_A$ is determined by matching the eigenenergies and eigenstates of the ideal dissipative dimer. The eigenenergies are
\begin{align}
E_{1,2}&=E_0\pm iJ_{\mathrm{eff}}\pm\frac{1}{2}
\left[E_A-\sqrt{8J^2+(E_A+2iJ_{\mathrm{eff}})^2}\right],\label{E1}\\
E_{3,4}&=E_0\pm iJ_{\mathrm{eff}}\pm\frac{1}{2}
\left[E_A+\sqrt{8J^2+(E_A+2iJ_{\mathrm{eff}})^2}\right].\label{E2}
\end{align}
The eigenstates corresponding to $E_{1,2}$ are
\begin{align}
V_1&=\left[1,0,\frac{E_A-\sqrt{8J^2+(E_A+2iJ_{\mathrm{eff}})^2}}{2J}
+\frac{iJ_{\mathrm{eff}}}{J},1\right],\label{E3}\\
V_2&=\left[-1,-\frac{E_A-\sqrt{8J^2+(E_A+2iJ_{\mathrm{eff}})^2}}{2J}
-\frac{iJ_{\mathrm{eff}}}{J},0,1\right].\label{E4}
\end{align}
The additional term in Eqs.~(\ref{E1}) and (\ref{E3})--(\ref{E4}) vanishes when
$E_A=i(2J^2/J_{\mathrm{eff}}-J_{\mathrm{eff}})$, corresponding to
$\Gamma=2J^2/J_{\mathrm{eff}}+J_{\mathrm{eff}}$.
Under this condition, the two eigenenergies become exactly
$E_{1,2}=E_0\pm iJ_{\mathrm{eff}}$, reproducing the ideal dissipative coupling. Importantly, such an exact correspondence cannot be achieved in the conventional three-site scheme without additional onsite compensation, as the effective dissipative coupling is accompanied by an unwanted onsite self-energy. In our scheme, coherent interference between the two auxiliary-mediated pathways leads to destructive interference of the onsite contributions at the operating energy, while constructive interference generates the desired dissipative coupling. This mechanism is further elucidated through perturbative elimination of the auxiliary degrees of freedom and a Lindblad master-equation formulation, whose jump operators reproduce the effective dissipative coupling (see Supplementary Note 1).

The auxiliary-site amplitudes scale as $J_{\mathrm{eff}}/J$, giving a relative intensity contribution of order $(J_{\mathrm{eff}}/J)^2$. Thus, for $J\gg J_{\mathrm{eff}}$, the corresponding eigenstates closely reproduce the ideal bonding and antibonding states, while the remaining two modes are predominantly localized on the auxiliary sites and spectrally separated along the imaginary-energy axis [Fig.~\ref{Fig1}(c-d)]. Reversing the sign of $\Gamma$ exchanges gain and loss between the auxiliary sites. The Hamiltonian satisfy $PH(\Gamma)P^{-1}=H(-\Gamma)$, where $H=\mathcal{H}-E_0I$ and $P$ is the parity operator defined in Methods section. Consequently, the eigenenergies remain unchanged, while the bonding and antibonding states are interchanged, reversing the effective dissipative coupling from $+iJ_{\mathrm{eff}}$ to $-iJ_{\mathrm{eff}}$.

\begin{figure*}[t]
\centering
\includegraphics[width =  \textwidth]{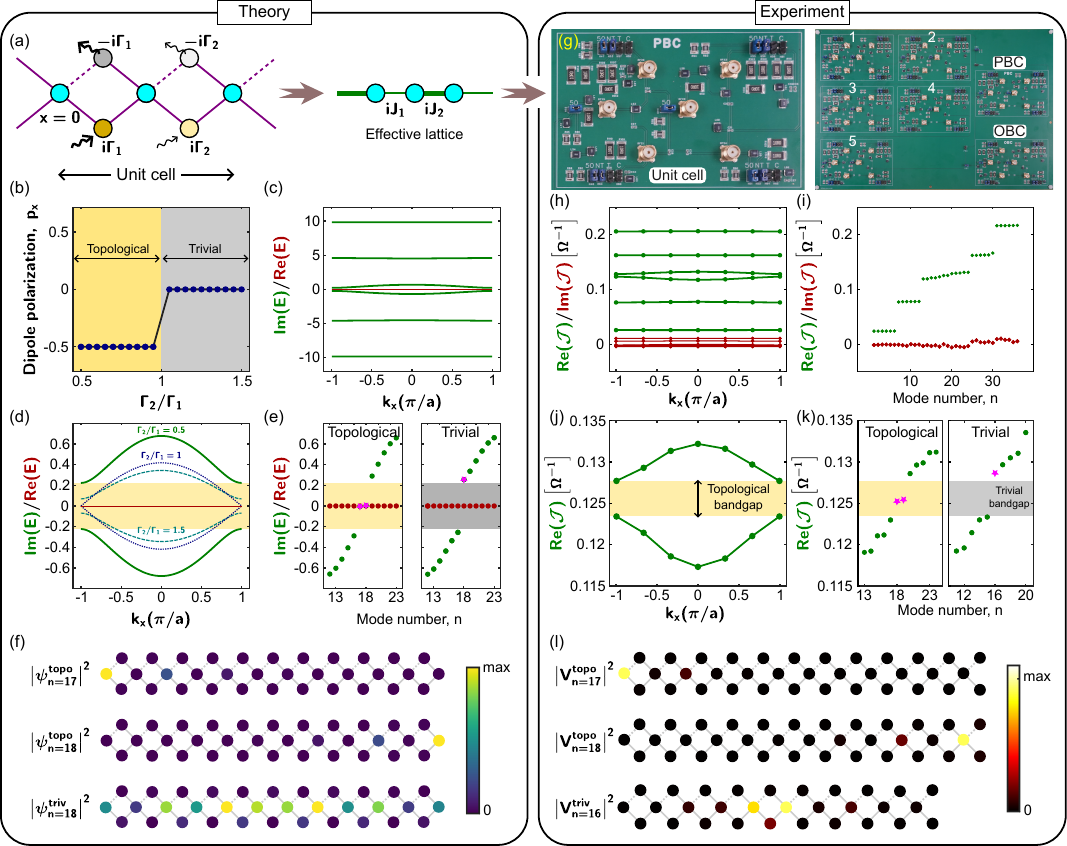}%
\caption{\textbf{Dipole topological dissipation.} \textbf{a--f} Theory. \textbf{a} one-dimensional unit cells of the full and effective lattices, where the gain/loss parameters $\Gamma_1$ and $\Gamma_2$ control the dissipative couplings. \textbf{b} Biorthogonal dipole polarization of the dissipative bands having $\mathrm{Im}(E)<0$ as a function of $\Gamma_2/\Gamma_1$, distinguishing topological and trivial phases. \textbf{c} Complex band structure with vanishing real energies and purely imaginary bands. The main-site bands lie near zero imaginary energy, while the auxiliary bands remain well separated. \textbf{d} Main-site bands for three representative values of $\Gamma_2/\Gamma_1$, illustrating the topological phase transition. \textbf{e} Imaginary eigenenergies of a finite chain with 12 main sites in the topological ($\Gamma_2/\Gamma_1=0.5$) and trivial ($\Gamma_2/\Gamma_1=2$) phases. Two topological edge modes appear at $\mathrm{Im}(E)=0$ within the imaginary bandgap in the topological phase and are absent in the trivial phase. \textbf{f} Spatial profiles of the selected eigenmodes in \textbf{e}. \textbf{g--l} Experiment. \textbf{g} Unit cell and complete lattice implemented on a PCB. \textbf{h--k} Spectra reconstructed from the measured circuit admittance matrix under PBC (\textbf{h,j}) and OBC (\textbf{i,k}) boundary conditions, showing good agreement with theory. \textbf{l} Spatial profiles of selected eigenmodes reconstructed from the measured admittance matrix. Magenta stars mark the corresponding modes.}
\label{Fig2}
\end{figure*}

\begin{figure*}[t]
\centering
\includegraphics[width =  0.9\textwidth]{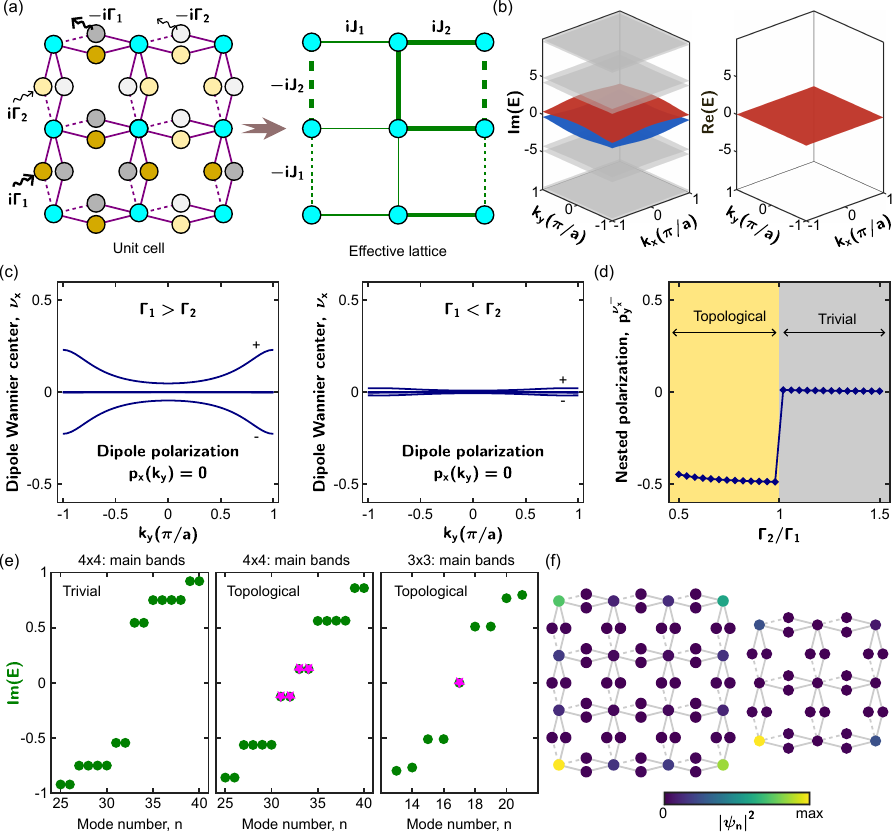}%
\caption{\textbf{Quadrupole topological dissipation: theory.} \textbf{a} Unit cells of the full and effective two-dimensional lattices. \textbf{b} Complex band structure showing purely imaginary bands, with the main-site bands highlighted in red and blue, while the real parts remain flat at $\mathrm{Re}(E)=0$. \textbf{c} Biorthogonal Wannier centers along $x$, calculated for bands with $\mathrm{Im}(E)<0$, showing vanishing dipole polarization in both regimes, $\Gamma_1>\Gamma_2$ and $\Gamma_2>\Gamma_1$. \textbf{d} Nested polarization of the lowest Wannier sector (-) in \textbf{c}, distinguishing the topological and trivial quadrupole phases. \textbf{e} Imaginary eigenenergies of finite lattices of different sizes in the trivial and topological regimes, showing the absence and presence of quadrupolar corner modes, respectively. \textbf{f} Spatial profiles of the topological corner modes for different lattice sizes, corresponding to the magenta stars in \textbf{e}.}
\label{Fig3}
\end{figure*}

\begin{figure*}[t]
\centering
\includegraphics[width =0.9\textwidth]{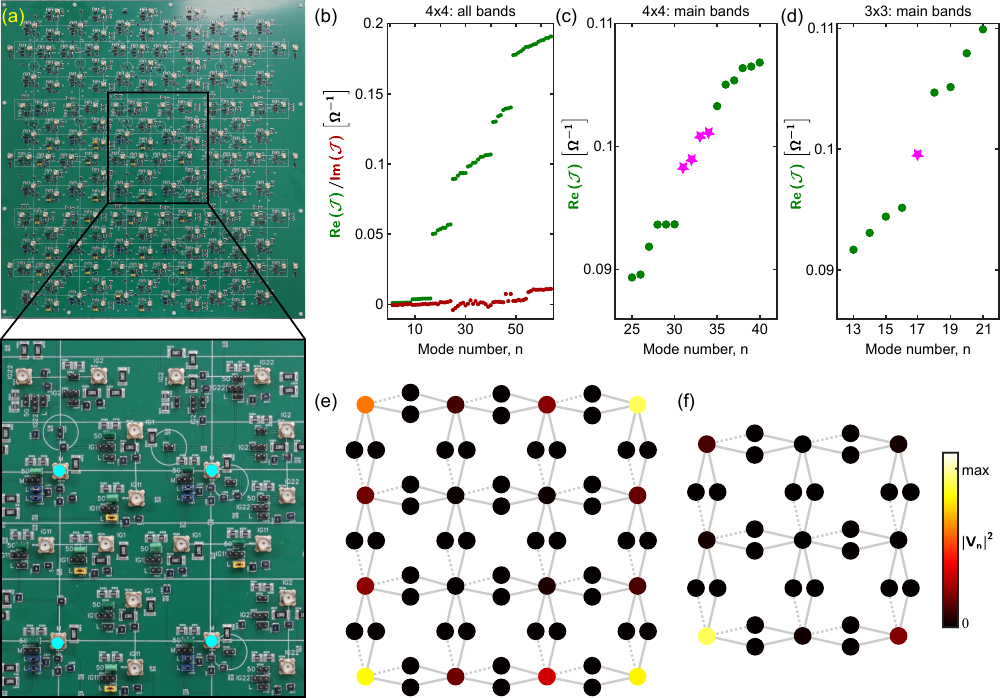}%
\caption{\textbf{Quadrupole topological dissipation: experiment.} \textbf{a} Photograph of the fabricated PCB and a magnified view of the unit cell (bottom), with main sites highlighted in cyan. \textbf{b} Experimentally reconstructed spectrum of a finite lattice with $4\times4$ main sites. \textbf{c} main-site bands extracted from \textbf{b}, revealing four topological quadrupole corner modes within the imaginary bandgap. \textbf{d} Corresponding spectrum for a $3\times3$ lattice, exhibiting a single topological corner mode within the bandgap. \textbf{e,f} Spatial profiles of the corner modes reconstructed from the measured circuit admittance matrices.}
\label{Fig4}
\end{figure*}

To understand the role of gain/loss, we examine the evolution of the four eigenenergies with $\Gamma$ [Fig.~\ref{Fig1}(e)]. Three distinct regimes emerge. For $|\Gamma|<2\sqrt{2}J$, the eigenenergies generally have both real and imaginary components. At $|\Gamma|=2\sqrt{2}J$, the eigenenergies coalesce pairwise at two exceptional points, beyond which the entire spectrum becomes purely imaginary. In this regime, where the desired dissipative coupling is realized, the two eigenstates closest to zero imaginary energy are predominantly localized on the main sites and approach the ideal dissipative dimer for $|\Gamma|\gg J$.

These spectral properties can be understood from three symmetries of the shifted Hamiltonian $H$. First, the system satisfies pseudo-anti-Hermiticity, $\eta H^\dagger\eta^{-1}=-H$, ensuring that the eigenenergies occur in pairs $E$ and $-E^*$. Second, it possesses parity-time ($\mathcal{PT}$) symmetry, $PH^*P^{-1}=H$, where $^*$ denotes complex conjugation associated with time reversal, giving the spectral pairing $E$ and $E^*$. Combining these two symmetries yields chiral symmetry, $SHS^{-1}=-H$, ensuring the pairing $E$ and $-E$. The corresponding symmetry operators are provided in Methods section.

Our scheme can, in principle, be implemented in a wide range of photonic platforms, including optical waveguide arrays \cite{PhysRevLett.116.213901,Weimann2017,PhysRevLett.121.075502,Kremer2020}, synthetic photonic lattices \cite{Yu2024}, and hybrid light--matter systems \cite{Yu2025}, where both intersite coupling and gain/loss can be engineered. Here, we choose electrical circuits because they offer a simple and flexible platform for independently controlling coupling and dissipation, along with straightforward fabrication and direct access to complex eigenvalues and spatial eigenmodes through electrical measurements \cite{Helbig2020,PhysRevResearch.2.023265,Zou2021,PhysRevLett.126.215302,Wu2022,Xie2025,dqf4-6fg5, PhysRevB.111.L241401,Wu2026,Jiang2026}. To demonstrate the proposed dissipative coupling, we construct the four-site system using coupled LCR resonators, as illustrated in Fig.~\ref{Fig1}(b). Each site is represented by an LC resonator, while capacitive and inductive connections provide opposite signs of intersite coupling, reproducing the required hopping configuration. Dissipation is introduced through resistors with values $R_0$ and $2R_0$, while the effective gain site is left without an additional resistor to minimize its loss. After subtracting a uniform loss background, the resulting differences in dissipation reproduce the effective gain/loss configuration of the Hamiltonian in Eq.~(\ref{Eq1}).

The circuit is described by Kirchhoff's law, $\mathbf{I}=\mathcal{J}(\omega)\mathbf{V}$, where $\mathbf{I}$ and $\mathbf{V}$ are the vectors of injected currents and node voltages, respectively, and $\mathcal{J}(\omega)$ is the circuit Laplacian (admittance matrix). Due to the factor $i$ relating the circuit Laplacian to the effective Hamiltonian, their real and imaginary spectral components are interchanged \cite{Lee2018,PhysRevB.99.161114}. Thus, purely imaginary eigenenergies in the tight-binding model correspond to real eigenvalues of the circuit Laplacian, and vice versa, apart from a uniform spectral shift. The fabricated PCB is shown in Fig.~\ref{Fig1}(f). By measuring and diagonalizing the circuit admittance matrix, we reconstruct the corresponding eigenvalues and spatial eigenmode profiles (see Supplementary Note 2).

\par\vspace{0.8em}
\noindent\textbf{Dipole topological dissipation}
\par\noindent
Having established a precise scheme for realizing purely imaginary dissipative coupling, we can now extend this building block to larger lattices and explore their topological properties. We first consider a one-dimensional SSH lattice [Fig.~\ref{Fig2}(a)]. Alternating gain/loss strengths $\Gamma_1$ and $\Gamma_2$ generate effective dissipative couplings $iJ_1$ and $iJ_2$, producing an SSH model with purely imaginary hopping amplitudes. We emphasize that, unlike previously explored non-Hermitian topological phases induced by onsite gain and loss \cite{PhysRevLett.121.213902,PhysRevLett.123.073601,Gao2021,PhysRevLett.133.233804,11511435}, the topology in our system arises directly from dissipative intersite coupling, with the topological bandgap and edge states appearing entirely in the imaginary-energy spectrum.

We characterize the topology through the biorthogonal dipole polarization $p_x$, which, unlike its Hermitian counterpart, is calculated using both left and right eigenstates of the non-Hermitian Hamiltonian \cite{Brody_2014,PhysRevLett.118.040401,Ghatak_2019,PhysRevX.9.041015}. Importantly, the pseudo-anti-Hermiticity of our system, allows the left eigenstate corresponding to a nondegenerate right eigenstate $|\psi_n^R\rangle$ to be constructed as $|\psi_n^L\rangle=\eta|\psi_n^R\rangle$, provided its eigenenergy is purely imaginary (see Supplementary Note 3). The biorthogonal polarization, evaluated for the bands with $\mathrm{Im}(E)<0$, takes the quantized values $-0.5$ and $0$ for $\Gamma_2/\Gamma_1<1$ and $\Gamma_2/\Gamma_1>1$, respectively, distinguishing the topological and trivial phases [Fig.~\ref{Fig2}(b)]. Since the effective dissipative coupling connects only opposite sublattices, the resulting SSH lattice preserves chiral symmetry, ensuring that its eigenenergies occur in pairs $E$ and $-E$, symmetric about zero energy. The full lattice exhibits purely imaginary bands, with $\mathrm{Re}(E)=0$ throughout. The main-site bands, which are of primary interest throughout this work, lie near zero imaginary energy and remain well separated from the auxiliary bands [Fig.~\ref{Fig2}(c)]. The topological transition occurs at $\Gamma_2/\Gamma_1=1$, marked by the closing and reopening of the imaginary-energy bandgap [Fig.~\ref{Fig2}(d)]. For a finite chain with 12 main sites, two topological edge modes emerge within the imaginary bandgap, while they are absent in the trivial phase [Fig.~\ref{Fig2}(e)]. Their spatial profiles confirm localization at opposite ends of the lattice, with the dominant contributions coming from the main sites [Fig.~\ref{Fig2}(f)]. The topological modes exhibit a characteristic sublattice polarization, with their amplitudes predominantly occupying the A-type sites, consistent with the chiral symmetry of the SSH lattice. Importantly, a conventional three-site dissipative coupling scheme introduces an additional onsite self-energy that varies with the coupling strength, preventing the realization of the desired topological phase without further compensation \cite{bk7q-6r9d} (see Supplementary Note 4).

For the experimental realization, we fabricate the dissipative SSH lattice using coupled LCR resonators on a PCB [Fig.~\ref{Fig2}(g)]. Electrical switches allow us to alternate between periodic (PBC) and open (OBC) boundary conditions, with different numbers of sites connected in each configuration. By measuring and diagonalizing the circuit admittance matrix, we reconstruct the corresponding eigenvalue spectra as shown in Figs.~\ref{Fig2}(h)--\ref{Fig2}(k) (see Methods for experimental details). The reconstructed spectra agree well with theory, including the emergence of topological edge modes within the dissipative bandgap. Small variations in the circuit components weakly break chiral symmetry, resulting in a slight asymmetry of the measured spectrum. Nevertheless, the edge modes remain well within the bandgap. The spatial profiles reconstructed from the measured admittance eigenvectors confirm localization at opposite ends of the lattice, while the trivial modes remain extended [Fig.~\ref{Fig2}(l)].

\par\vspace{0.8em}
\noindent\textbf{Quadrupole topological dissipation}
\par\noindent
The flexibility of our scheme allows us to extend dissipative coupling to higher-dimensional topological lattices. We demonstrate this by constructing a two-dimensional dissipative counterpart of the Benalcazar--Bernevig--Hughes (BBH) quadrupole model \cite{doi:10.1126/science.aah6442}, in which the topology is encoded entirely in the imaginary-energy spectrum. As illustrated in Fig.~\ref{Fig3}(a), the full lattice consists of primary sites connected through auxiliary sites with alternating gain/loss strengths $\Gamma_1$ and $\Gamma_2$, generating an effective quadrupole lattice with purely imaginary couplings $\pm iJ_1$ and $\pm iJ_2$. The sign of each dissipative coupling can be reversed by interchanging gain and loss between the corresponding auxiliary sites, enabling the required $\pi$-flux configuration around each plaquette without modifying the coherent intersite couplings. The effective Hamiltonian is anti-Hermitian and preserves chiral symmetry, resulting in purely imaginary eigenenergies that occur in pairs symmetric about zero. The corresponding main-site bands are well separated from the auxiliary bands [Fig.~\ref{Fig3}(b)].

To characterize the quadrupole topology, we calculate the biorthogonal Wannier bands along $x$ using the left and right eigenstates associated with the bands satisfying $\mathrm{Im}(E)<0$. Unlike the one-dimensional SSH lattice, the quadrupole model contains degenerate bands, for which the left eigenstates cannot be uniquely identified with $\eta|\psi_n^R\rangle$ on a band-by-band basis. Instead, we construct a biorthonormal basis within the degenerate subspace, satisfying $\langle\psi_m^L|\psi_n^R\rangle=\delta_{mn}$ (see Supplementary Note 5). The resulting dipole polarization vanishes in both regimes, $\Gamma_1>\Gamma_2$ and $\Gamma_1<\Gamma_2$ [Fig.~\ref{Fig3}(c)]. However, the nested polarization of the lowest Wannier sector changes from $-0.5$ to $0$ across the transition at $\Gamma_2/\Gamma_1=1$, distinguishing the topological and trivial quadrupole phases [Fig.~\ref{Fig3}(d)]. An analogous analysis of the Wannier bands along $y$ yields a quantized quadrupole moment $q_{xy}=2p_x^{\nu_y^-}p_y^{\nu_x^-}$ (modulo 1), taking the values approximately $0.5$ and $0$ in the topological and trivial phases, respectively.

For experimental feasibility, we consider a relatively small lattice with $4\times4$ main sites. In the topological regime, four corner modes appear within the imaginary bandgap, while they are absent in the trivial regime [Fig.~\ref{Fig3}(e)]. Due to the finite system size, the corner modes interact and hybridize, leading to a splitting of their imaginary eigenenergies. Increasing the lattice size suppresses this interaction, and the four corner modes gradually approach degeneracy at zero imaginary energy (see Supplementary Note 5). Alternatively, an odd-sized lattice with $3\times3$ main sites exhibits a distinct boundary termination, in which only one corner supports the topological configuration while the remaining three are trivial. Consequently, a single corner mode emerges within the imaginary-energy bandgap, pinned at zero energy and free from hybridization with other corner modes. Its spatial profile confirms strong localization at the topological corner [Fig.~\ref{Fig3}(f)].

Finally, we experimentally demonstrate quadrupole topological dissipation using a two-dimensional lattice of coupled LCR resonators fabricated on a PCB [Fig.~\ref{Fig4}(a)]. While the conventional BBH model has also been realized in electrical circuits \cite{Imhof2018}, our approach differs by realizing quadrupole topology through purely dissipative couplings. Both positive and negative dissipative couplings are realized by interchanging the resistor configurations of the auxiliary sites, effectively reversing their relative gain and loss without modifying the intersite couplings. By measuring and diagonalizing the circuit admittance matrix, we reconstruct the complex admittance spectrum and the corresponding eigenmodes.

For the $4\times4$ lattice, the reconstructed spectrum shows well-separated main-site and auxiliary bands [Fig.~\ref{Fig4}(b)]. Focusing on the main-site spectrum, we identify four corner modes within the dissipative bandgap, with a small splitting arising from their finite-size hybridization, in agreement with theory [Fig.~\ref{Fig4}(c)]. For the $3\times3$ lattice, the different boundary termination supports a single corner mode at the center of the dissipative bandgap [Fig.~\ref{Fig4}(d)]. The spatial profiles reconstructed from the measured admittance eigenvectors confirm the localization of these modes at the corners [Figs.~\ref{Fig4}(e,f)], providing experimental evidence of quadrupole topology in dissipative bands. We note that realizing these corner modes using the conventional three-site dissipative coupling scheme is less straightforward, as the two-dimensional lattice introduces nonuniform onsite self-energy contributions (see Supplementary Note 6).

\par\vspace{0.8em}
\noindent\textbf{Discussion}
\par\noindent

Our results establish a general framework for engineering dissipative interactions in coherent wave systems. The central principle of our approach is to exploit coherent interference between two auxiliary-mediated pathways, where destructive interference cancels the induced onsite self-energy at the operating energy, while constructive interference generates the desired purely dissipative intersite coupling. This distinction becomes particularly important in finite and higher-dimensional lattices, where conventional auxiliary-mediated coupling schemes introduce coordination-dependent onsite contributions that can alter the desired symmetries and boundary-state properties. By cancelling these contributions at the level of the individual coupling element, our scheme enables the construction of complex dissipative lattices without requiring additional site-dependent compensation.

An important feature of our approach is the independent control of the magnitude and sign of dissipative interactions. In particular, reversing the auxiliary gain/loss configuration changes the sign of the effective coupling without modifying the coherent intersite connections. This provides a convenient mechanism for engineering nontrivial hopping configurations, including the $\pi$-flux pattern required for quadrupole topology. As concrete demonstrations of the versatility of our scheme, we realize dipole and quadrupole topological phases in spatially coupled wave systems, where the relevant bandgaps and boundary modes are governed by decay rates rather than conventional energy splitting. The observation of corner modes in different boundary geometries further highlights the role of lattice termination in controlling the number and spatial localization of topological states. The experimental realization using coupled electrical resonators establishes the feasibility of engineering higher-dimensional dissipative lattices through coherent interference. Importantly, the underlying interference mechanism is not restricted to electrical circuits and could be extended to other wave systems, including coupled optical resonators and hybrid light--matter systems, opening new possibilities for exploring the interplay of dissipative interactions, topology, and nonlinearity, with potential applications in collective mode control and unconventional topological lasing.

\par\vspace{0.8em}
\noindent\textbf{Author contributions}
\par\noindent
S.M. conceived the original idea through discussions with R.B., F.G., and B.Z. M.D., D.S., R.B., and S.M. carried out the theoretical analysis and numerical simulations. X.X. and F.G. fabricated the samples and performed the experiments, with help from M.S., G-G.L., R.B., S.M., and B.Z. M.D., X.X., and S.M. prepared the manuscript with input from all authors. All authors contributed to discussions and interpretation of the results. F.G., B.Z., and S.M. jointly supervised the project.

\par\vspace{0.8em}
\noindent\textbf{Funding}
\par\noindent
This work is supported by the Industrial Research and Consultancy Centre (IRCC), Indian Institute of Technology Bombay, Seed Grant No. RD/0525-IRCCSH0-006.  B.Z. is supported by Singapore National Research Foundation Thematic Competitive Research Program under Grant No. NRF-T-CRP-2025-0004, Singapore Ministry of Education Academic Research Fund Tier 2 under Grant No. MOE-T2EP50123-0007, and Nanyang Technological University. F. G. is supported by the Key Research and Development Program of the Ministry of Science and Technology under grants No. 2022YFA1404902, 2024YFA1408900, the National Natural Science Foundation of China No. 62671553  and the Zhejiang Provincial Natural Science Foundation under grant No. LR25F010002.

\bibliography{Maintext}
\end{document}